\documentclass[doublecol,final]{epl2}
\usepackage[T1]{fontenc}
\usepackage[utf8]{inputenc}
\usepackage{lmodern}
\usepackage{amsmath,amssymb}
\usepackage[hidelinks,bookmarks=false]{hyperref}
\hypersetup{
  pdftitle={On the gravitational Stefan-Boltzmann law for gravitational waves}
}

\title{On the Gravitational Stefan--Boltzmann law for Linearised Gravitational Waves}
\author{S. C. Ulhoa\inst{1,2}\thanks{Corresponding author: \email{sc.ulhoa@gmail.com}}
  \and A. F. Santos\inst{3}
  \and R. G. G. de Amorim\inst{2,4}
  \and L. V. A. Cunha\inst{1}}
\institute{
  \inst{1} Instituto de F\'isica, Universidade de Bras\'ilia,
  70910-900, Bras\'ilia, DF, Brazil\\
  \inst{2} Canadian Quantum Research Center, 106-460 Doyle Ave,
  Kelowna, British Columbia V1Y 0C2, Canada\\
  \inst{3} Programa de P\'{o}s-Gradua\c{c}\~{a}o em F\'{\i}sica, Instituto de F\'{\i}sica, Universidade Federal de Mato Grosso, Cuiab\'{a}, Brazil\\
  \inst{4} Faculdade de Ci\^encias e Tecnologias em Engenharia,
  Universidade de Bras\'ilia, Bras\'ilia, DF, Brazil
}

\abstract{
The letter deals with the gravitational Stefan--Boltzmann law and the spatial energy-momentum components of a linearised gravitational wave, obtained using the teleparallel equivalent of general relativity and thermo field dynamics. In a leading local-equilibrium approximation, the thermal energy density is proportional to the fourth power of the temperature, whereas the transverse coordinate stresses depend explicitly on the two wave polarisations. Both the energy density and the spatial components are calculated from the same point-separated operator. The finite weak-field thermal contribution is retained, rather than removed by an additional reference subtraction. The coordinate components of the resulting tensor retain the time dependence of the wave. This formulation connects gravitational thermodynamics to the weak radiative metric probed by interferometers, with temperature remaining an independent state variable rather than being inferred from the measured strain.
}

\begin{document}
\maketitle

\section{Introduction}

The direct observation of gravitational waves by LIGO made
the radiative perturbations of the space-time metric accessible
to experimental investigation. For GW150914, the strain reaching
the terrestrial detectors was of order \(10^{-21}\), although
the binary black hole merger that generated it involved strong
gravitational fields~\cite{abbott2016}. The small amplitude in
the detector region places these waves within the weak-field
regime used to derive the gravitational energy-momentum
expectation value in
Refs.~\cite{ulhoascattering,ulhoathermal}. These observations
therefore provide an experimental motivation for investigating
the thermal properties of gravitational waves within that
approximation.

Electromagnetic radiation provides a useful analogy for this
investigation. Maxwell's equations describe the classical
dynamics of the electromagnetic field, while its statistical
description introduces temperature and leads to the
Stefan--Boltzmann law. Similarly, the classical description
of gravitational waves can be complemented by a statistical
treatment of the gravitational field. This motivates the
construction of a finite-temperature description in which
the thermal energy density and stresses can be evaluated
for a gravitational-wave configuration.

Calculating these quantities requires a gravitational
energy-momentum expression suitable for statistical averaging.
The localisation of gravitational energy is a longstanding
problem in the metric formulation of general relativity.
The teleparallel equivalent of general relativity (TEGR)
provides the gravitational energy-momentum tensor adopted
here~\cite{maluf}. Its field equations are equivalent to
Einstein's equations, and its tetrad formulation furnishes
a balance equation for the energy-momentum contained within
a finite volume. The tetrad fields also specify the observers
relative to whom the energy-momentum and the thermal state
are defined.

Thermo field dynamics (TFD) implements finite temperature
in real time through a doubled Hilbert space and a Bogoliubov
transformation~\cite{takahashi,khanna2009}. This general
statistical construction is applied here to the gravitational
field. The weak-field graviton propagator developed within
TEGR in Ref.~\cite{ulhoascattering} was combined with TFD
to obtain a gravitational Stefan--Boltzmann law in
Ref.~\cite{ulhoathermal}. Related applications have considered
regular black holes and the Kerr
geometry~\cite{ulhoaregular,ulhoakerr}. The weak-field
construction provides the starting point for the present
application to a linearised gravitational wave with two
explicitly time-dependent polarisations.

In this letter we evaluate the thermal energy density and
all nonzero spatial components of the gravitational
energy-momentum tensor for a linearised plane wave.
The calculation uses a single point-separated energy-momentum
operator within a leading local-equilibrium approximation,
with temperature entering as an independent state variable.
We examine the resulting temperature dependence and the
role of the two wave polarisations in the thermal components.

\textit{Notation.---}
We use units in which \(G=c=\hbar=k_B=1\).
Greek indices denote space-time components,
while Latin indices denote Lorentz-frame
components; both range from 0 to 3. Spatial indices
\(i,j,\ldots\) range from 1 to 3. The temporal and spatial
components are labelled by \(0,i\) for space-time indices
and by \((0),(i)\) for Lorentz-frame indices.

\section{The Stefan--Boltzmann law for Gravitational Waves}

The TEGR is formulated in terms of the tetrad fields
\(e^a{}_\mu\)~\cite{maluf}. They yield the metric tensor,
\(g_{\mu\nu}=e^a{}_\mu e^b{}_\nu\,\eta_{ab}\), where
\(\eta_{ab}=(-1,+1,+1,+1)\) raises and lowers SO(3,1) indices,
and they establish the local reference frame of an observer. A set
of tetrad fields is adapted to the observers whose four-velocity
is \(e_{(0)}{}^\mu\). The torsion tensor is
\begin{equation}
T_{a\mu\nu}=\partial_\mu e_{a\nu}-\partial_\nu e_{a\mu},
\label{eq:torsion}
\end{equation}
and \(T_{abc}=e_b{}^\mu e_c{}^\nu T_{a\mu\nu}\). With the tensor
\begin{equation}
\Sigma^{abc}=\tfrac14\left(T^{abc}+T^{bac}-T^{cab}\right)
            +\tfrac12\left(\eta^{ac}T^b-\eta^{ab}T^c\right),
\label{eq:sigma}
\end{equation}
where \(T_a=T^b{}_{ba}\), the field equations of the TEGR in vacuum
read~\cite{maluf}
\begin{equation}
\partial_\nu\left(e\,\Sigma^{a\lambda\nu}\right)
=\frac{1}{4k}\,e\,e^a{}_\mu\,t^{\lambda\mu}.
\label{eq:field}
\end{equation}
Here \(e=\det(e^a{}_\mu)\), \(k=1/16\pi\), and
\begin{equation}
t^{\lambda\mu}
=k\left(4\Sigma^{bc\lambda}T_{bc}{}^\mu
       -g^{\lambda\mu}\Sigma^{bcd}T_{bcd}\right)
\label{eq:tegr}
\end{equation}
is the gravitational energy-momentum tensor. Since
\(\Sigma^{a\lambda\nu}=-\Sigma^{a\nu\lambda}\), Eq.~\eqref{eq:field}
implies \(\partial_\lambda(e\,e^a{}_\mu t^{\lambda\mu})=0\). This
balance equation yields the gravitational energy-momentum \(P^a\)
contained within a volume \(V\). It is covariant under global
SO(3,1) transformations, while retaining the dependence on the frame,
i.e.\ on the observers to whom the tetrad fields are
adapted~\cite{maluf}. No symmetry of the full nonlinear
\(t^{\lambda\mu}\) is assumed.

The thermal average of \(t^{\lambda\mu}\) is evaluated in the weak
field approximation of
Refs.~\cite{ulhoascattering,ulhoathermal},
\begin{equation}
g_{\mu\nu}=\eta_{\mu\nu}+h_{\mu\nu},
\label{eq:weak}
\end{equation}
for which the tetrad fields are
\(e_{a\mu}\simeq\eta_{a\mu}+\tfrac12h_{a\mu}\). In this letter
\(h_{\mu\nu}\) is a linearised plane gravitational wave. For a wave
propagating along the positive \(z\) direction, the
transverse-traceless (TT) line element is~\cite{schutz2009}
\begin{align}
ds^2={}&-dt^2+(1+h_+)\,dx^2+(1-h_+)\,dy^2
       \nonumber\\
      &+2h_\times\,dx\,dy+dz^2,
\label{eq:metric}
\end{align}
where the amplitudes \(h_+\) and \(h_\times\) are functions of
\(t-z\). Both amplitudes are small. Terms quadratic in them are
discarded, and indices on \(h_{\mu\nu}\) are raised with
\(\eta^{\mu\nu}\). To this order the inverse metric tensor is
\begin{equation}
g^{\mu\nu}=
\begin{pmatrix}
-1&0&0&0\\
0&1-h_+&-h_\times&0\\
0&-h_\times&1+h_+&0\\
0&0&0&1
\end{pmatrix}.
\label{eq:inverse}
\end{equation}
We choose the tetrad fields adapted to static observers. This frame
is established by the conditions \(e_{(0)}{}^i=0\),
\(e_{(3)}{}^\mu=(0,0,0,1)\) and \(e_{(1)2}=e_{(2)1}\), and reads
\begin{equation}
e_{a\mu}=
\begin{pmatrix}
-1&0&0&0\\
0&1+\tfrac12h_+&\tfrac12h_\times&0\\
0&\tfrac12h_\times&1-\tfrac12h_+&0\\
0&0&0&1
\end{pmatrix},
\label{eq:tetrad}
\end{equation}
where \(a\) labels the rows and \(\mu\) the columns. It satisfies
Schwinger's time gauge condition \(e_{(i)}{}^0=0\)~\cite{maluf}, and the four-velocity of the
observers is \(e_{(0)}{}^\mu=(1,0,0,0)\). This fixes the frame
relative to which the thermal state and the reported energy density
are defined.

In the weak field approximation, the graviton propagator is defined
by the tetrad fields as
\(\langle e_{b\lambda},e_{d\gamma}\rangle\)~\cite{ulhoascattering}.
Contracted with \(g^{\lambda\gamma}\eta^{bd}\), it leads to the Green
function~\cite{ulhoathermal}
\begin{equation}
G_0(x-x')=-\frac{i64\pi}{q^2},
\label{eq:green}
\end{equation}
where \(q=x-x'\), \(q^2=g_{\rho\sigma}q^\rho q^\sigma\), and the
causal prescription is understood. To avoid a product of field
operators at the same space-time point, the expectation value of the
gravitational energy-momentum tensor is written as~\cite{ulhoathermal}
\begin{equation}
\langle t^{\lambda\mu}(x)\rangle
=\lim_{x'\to x}\mathcal D^{\lambda\mu}\,G_0(x-x'),
\label{eq:vev}
\end{equation}
where the differential operator is
\begin{equation}
\mathcal D^{\lambda\mu}
=4ik\left(-5g^{\lambda\mu}g^{\rho\sigma}
       \partial'_\rho\partial_\sigma
      +2g^{\mu\nu}g^{\lambda\rho}
       \partial'_\rho\partial_\nu\right).
\label{eq:operator}
\end{equation}
At leading order in a local derivative expansion, the metric tensor
is held fixed at the point \(x\) where the limit is taken. All
derivatives in Eq.~\eqref{eq:operator} act on the arguments of the
Green function, not on \(g_{\mu\nu}\), and the same metric tensor
must be used in \(q^2\) and in the index contractions.
Equation~\eqref{eq:green} is the weak-field Green function with
\(q^2\) formed with the metric tensor at \(x\), not an exact Green
function on an arbitrary time-dependent geometry.

TFD expresses the thermal average of this tensor. For an equilibrium
Hamiltonian \(H\), TFD represents a statistical average
as~\cite{takahashi,khanna2009}
\begin{equation}
\langle A\rangle_\beta
=\frac{\operatorname{Tr}(e^{-\beta H}A)}
       {\operatorname{Tr}(e^{-\beta H})}
=\langle0(\beta)|A|0(\beta)\rangle,
\label{eq:average}
\end{equation}
where \(\beta=T^{-1}\) and \(T\) is the temperature. The thermal vacuum state \(|0(\beta)\rangle\) belongs to the enlarged Hilbert space \(\mathcal{S}\otimes\widetilde{\mathcal{S}}\), where \(\mathcal{S}\) denotes the Hilbert space of the original physical system and \(\widetilde{\mathcal{S}}\) represents its auxiliary (tilde) counterpart. For each bosonic mode
the thermal annihilation operator is
\begin{equation}
a_{\mathbf k}(\beta)
=u_{\mathbf k}a_{\mathbf k}
 -v_{\mathbf k}\widetilde a_{\mathbf k}^{\dagger},
\label{eq:bogoliubov}
\end{equation}
where
\(v_{\mathbf k}^2=(e^{\beta\omega_{\mathbf k}}-1)^{-1}\) and
\(u_{\mathbf k}^2-v_{\mathbf k}^2=1\).
Together with its tilde counterpart, this transformation preserves
the bosonic commutators. Physical observables act in the non-tilde
sector, and temperature enters the state without replacing the real
time of the field operators.

For the compactification parameter \(\alpha=(\beta,0,0,0)\), the Bose
factor
\(\sum_{\ell=1}^{\infty}e^{-\ell\beta\omega}\)
gives the physical component of the thermal Green
function~\cite{ulhoathermal},
\begin{align}
G_0^{(11)}(x-x';\beta)&=G_0(x-x')
       +\overline G{}_0^{(11)}(x-x';\beta),
       \label{eq:split}\\
\overline G{}_0^{(11)}(x-x';\beta)
 &=2\sum_{\ell=1}^{\infty}G_0\bigl(x-x'-i\ell\beta e_{(0)}\bigr),
       \label{eq:images}
\end{align}
where \(e_{(0)}\) denotes the components \(e_{(0)}{}^\mu\) of the
frame, which satisfy
\(g_{\mu\nu}e_{(0)}{}^\mu e_{(0)}{}^\nu=-1\).
The superscript \((11)\) labels the physical, non-tilde component,
not a space-time component. The imaginary displacement encodes
the thermal occupation numbers; it does not equate observation
time with inverse temperature.

The finite thermal contribution is consequently
\begin{align}
\mathcal T^{\lambda\mu}(x;\beta)
 &=\lim_{x'\to x}\mathcal D^{\lambda\mu}\,
       \overline G{}_0^{(11)}(x-x';\beta) \nonumber\\
 &=\langle t^{\lambda\mu}(x)\rangle_\beta
       -\langle t^{\lambda\mu}(x)\rangle ,
\label{eq:thermal}
\end{align}
where the difference is formed before the limit is taken.
Equation~\eqref{eq:thermal} specifies the thermal part of the
expectation value, as in the original TFD--TEGR
construction~\cite{ulhoathermal}. The full, unsubtracted expectation
value remains the sum of the zero-temperature part and
\(\mathcal T^{\lambda\mu}\). The former is not evaluated here;
Eq.~\eqref{eq:thermal} isolates the finite thermal sector.

There is no additional subtraction
\(\mathcal T^{\lambda\mu}[g,T]-\mathcal T^{\lambda\mu}[\eta,T]\)
of the weak-field thermal tensor obtained with \(\eta_{\mu\nu}\)
in this letter. Such a subtraction selects the thermal excess
relative to a different geometry, as in the regular-black-hole
calculation~\cite{ulhoaregular}; it is distinct from separating
the zero-temperature singular term in Eq.~\eqref{eq:split}.
Retaining the finite weak-field thermal term is essential to the
quantity considered here. Thus ``without reference regularisation''
means keeping the complete thermal contribution, not assigning a
finite value to the bare zero-temperature singularity.

The approximation contains two independent restrictions:
linearisation in the wave amplitudes and neglect of derivatives
of the metric tensor inside the thermal Green function. If
\(\Omega_{\rm GW}\) denotes a characteristic angular frequency of the
wave, a sufficient condition for the latter is
\begin{equation}
\beta\,\Omega_{\rm GW}\ll1,
\label{eq:adiabatic}
\end{equation}
while the former requires \(|h_+|\ll1\) and \(|h_\times|\ll1\).
The thermal correlation scale is then short compared with the
scale of variation of the waveform. Equations
\eqref{eq:green}--\eqref{eq:thermal} are used locally at each \(x\);
they do not assert a global equilibrium state on the radiative
space-time. General time-dependent TFD requires an additional
construction of the evolving statistical state~\cite{kimkhanna}.
Here thermalisation denotes the thermal-state construction, not
a calculation of a graviton relaxation rate.

The local prescription allows the full tensor to be evaluated
without inferring the spatial components from thermodynamics.
For a fixed metric tensor, with
\(q_\rho=g_{\rho\sigma}q^\sigma\), one has
\begin{equation}
\partial'_\rho\partial_\sigma\frac{1}{q^2}
=\frac{2g_{\rho\sigma}}{(q^2)^2}
 -\frac{8q_\rho q_\sigma}{(q^2)^3}.
\label{eq:derivative}
\end{equation}
Contracting with \(g^{\rho\sigma}\) gives zero away from the
singularity at \(q=0\). Each thermal image is separated
from it. At \(q=-i\ell\beta e_{(0)}\), therefore,
\begin{equation}
\partial'_\rho\partial_\sigma\frac{1}{q^2}
=\frac{2g_{\rho\sigma}+8e_{(0)\rho}e_{(0)\sigma}}{(\ell\beta)^4}.
\label{eq:image-derivative}
\end{equation}
The first term in Eq.~\eqref{eq:operator} vanishes on every
image, while the second gives
\begin{equation}
\mathcal T^{\lambda\mu}
=128\sum_{\ell=1}^{\infty}
  \frac{g^{\lambda\mu}+4e_{(0)}{}^\lambda e_{(0)}{}^\mu}
       {(\ell\beta)^4}.
\label{eq:sum}
\end{equation}
Using \(\zeta(4)=\pi^4/90\), we obtain
\begin{equation}
\mathcal T^{\lambda\mu}
=\frac{\sigma_g T^4}{3}
 \left(g^{\lambda\mu}+4e_{(0)}{}^\lambda e_{(0)}{}^\mu\right),
\label{eq:result}
\end{equation}
where \(\sigma_g=64\pi^4/15\) is the constant of the gravitational
Stefan--Boltzmann law of Ref.~\cite{ulhoathermal}.
Equation~\eqref{eq:result} holds at zeroth derivative order of
the local approximation and through first order in the amplitudes
when applied to Eq.~\eqref{eq:metric}. The coefficient is that of
the contracted TEGR propagator used in
Ref.~\cite{ulhoathermal}; no independent change to a differently
normalised graviton propagator is made.

In the coordinates of Eq.~\eqref{eq:metric}, the nonzero
components are
\begin{equation}
\begin{aligned}
\mathcal T^{00}&=\frac{64\pi^4}{15}T^4,\\
\mathcal T^{11}&=\frac{64\pi^4}{45}T^4\left[1-h_+(t-z)\right],\\
\mathcal T^{22}&=\frac{64\pi^4}{45}T^4\left[1+h_+(t-z)\right],\\
\mathcal T^{12}&=\mathcal T^{21}
               =-\frac{64\pi^4}{45}T^4\,h_\times(t-z),\\
\mathcal T^{33}&=\frac{64\pi^4}{45}T^4.
\end{aligned}
\label{eq:components}
\end{equation}
It should be noted that the wave effect, through the
polarisations, appears only in the transverse components
\(\mathcal T^{11}\), \(\mathcal T^{22}\) and
\(\mathcal T^{12}=\mathcal T^{21}\), whereas
\(\mathcal T^{00}\) and \(\mathcal T^{33}\) are independent
of \(h_+\) and \(h_\times\). A thermodynamic pressure
would involve the off-diagonal components, and therefore
products of the polarisations, which are nonlinear in the
wave amplitudes. Such terms lie beyond the weak-field
regime considered here, so we do not define a thermodynamic
pressure. We instead consider an effective pressure. Since
the wave propagates along the \(z\) direction, it is natural
to identify \(\mathcal T^{33}\) as the pressure on a surface
aligned with the wave. Equation~\eqref{eq:components} then
gives \(p_z=\mathcal T^{33}=\mathcal T^{00}/3\). Combined with
the first law of thermodynamics, this relation yields the
\(T^4\) dependence known for the weak-field graviton gas of
Ref.~\cite{ulhoathermal}.

\section{Conclusions}
We have obtained the gravitational Stefan--Boltzmann law
and the complete set of nonzero spatial thermal components
for a linearised TT wave in a leading local-equilibrium
TEGR--TFD prescription. The result is
\(\mathcal T^{00}=64\pi^4T^4/15\), with transverse coordinate
stresses explicitly determined by \(h_+(t-z)\) and
\(h_\times(t-z)\).

The gravitational law has the same structure as the
electromagnetic one: the energy density is proportional to
\(T^4\) and the longitudinal pressure is
\(p_z=\mathcal T^{00}/3\). Restoring the SI,
\(\mathcal T^{00}=(64\pi^4/15)(k_BT)^4/(\hbar c)^3\), which
is \(64\pi^2\) times the electromagnetic value
\((\pi^2/15)(k_BT)^4/(\hbar c)^3\). This factor follows from
the normalisation of the TEGR graviton propagator. At
\(T=300\,\mathrm{K}\) the gravitational energy density is
\(\approx3.9\times10^{-3}\,\mathrm{J/m^3}\), compared with
\(\approx6.1\times10^{-6}\,\mathrm{J/m^3}\) for
electromagnetic radiation, and the corresponding pressure is
\(\approx1.3\times10^{-3}\,\mathrm{Pa}\).

The wave effect enters only through the transverse components.
Relative to the pressure in the absence of the wave,
\(p=\mathcal T^{00}/3\), the \(x\) and \(y\) components are
corrected by \(\mp p\,h_+(t-z)\), with opposite signs, and the
polarisation \(h_\times\) appears in the off-diagonal stress.
For \(h\sim10^{-21}\), as in GW150914, and
\(T=300\,\mathrm{K}\), this correction is
\(\sim10^{-24}\,\mathrm{Pa}\), a fractional modulation of
\(\sim10^{-21}\) of the thermal pressure, oscillating at the
frequency of the wave. Since \(\mathcal T^{00}\) and
\(\mathcal T^{33}\) are independent of \(h_+\) and
\(h_\times\), a detector must have its sensitive surface
perpendicular to the propagation direction \(z\), with its
normal along \(x\) or \(y\), to register the wave effect.
The finite weak-field thermal contribution has been
preserved throughout, without a further geometric reference
subtraction. Our result is restricted to small amplitudes
and a slowly varying geometry over the thermal correlation
scale, and the temperature remains an independent state
variable.

\section{Conflicts of interest}
The authors declare that they have no conflicts of interest.

\section{Acknowledgment}

This work by A.~F.~Santos is partially supported by National Council for Scientific and Technological Development - CNPq project No. 312406/2023-1.

\end{document}